\documentclass[preprint,aps,showpacs]{revtex4}

\usepackage{graphicx}

\usepackage{bm}

\usepackage{threeparttable} 
\usepackage{setspace} 
\begin{document}

\title{On the self-polarization of positrons accompanying their
channeling radiation in bent crystals }

\author{V.G. Baryshevsky}
\affiliation{Research Institute for Nuclear Problems, Belarusian
    State University, Minsk, Belarus}
\author{L. Bandiera}
\affiliation{INFN Sezione di Ferrara, Ferrara, Italy}
\author{V. Guidi}
\affiliation{INFN Sezione di Ferrara, Ferrara, Italy}
\affiliation{Universit\`{a} degli Studi di Ferrara, Ferrara, Italy}
\author{V.V. Haurylavets}
\affiliation{Research Institute for Nuclear Problems, Belarusian
    State University, Minsk, Belarus}
\author{A.S. Lobko}
\affiliation{Research Institute for Nuclear Problems, Belarusian
    State University, Minsk, Belarus}
\author{A. Mazzolari}
\affiliation{INFN Sezione di Ferrara, Ferrara, Italy}
\affiliation{Universit\`{a} degli Studi di Ferrara, Ferrara, Italy}
\author{G. Patern\`{o}}
\affiliation{INFN Sezione di Ferrara, Ferrara, Italy}
\author{M. Romagnoni}
\affiliation{INFN Sezione di Ferrara, Ferrara, Italy}
\affiliation{Universit\`{a} degli Studi di Ferrara, Ferrara, Italy}
\author{A. Sytov}
\affiliation{INFN Sezione di Ferrara, Ferrara, Italy}
\author{Victor V. Tikhomirov}

\affiliation{Research Institute for Nuclear Problems, Belarusian
State University, Minsk, Belarus}

\date{\today}

\begin{abstract}
An experiment is proposed to observe the occurrence of
polarization of high-energy positrons during radiation under
channeling conditions in bent crystals. This effect is an example
of "strong field effects" that manifest themselves when the
strength of the electric field in the particle rest frame reaches
the Schwinger's value of $1.32\times10^{16}$ volts/cm. The
probability of positron emission, taking into account the recoil
effect, the spin dependence and both incoherent scattering and
radiation processes was calculated using the previously developed
method based on the Bayer-Katkov formula. It is  demonstrated
numerically that the main mechanism for the occurrence of
polarization in a strong crystal field is not the spin flip
process, which plays a key role in storage rings, but the
dependence of the emission probability on the spin projection onto
the magnetic field direction in the particle rest frame.  The most
statistically favored value of positron polarization is 15 \% for
120 GeV energy and 293 K Ge crystal temperature and 30 \% for 287
GeV and 100 K. The same radiation spin dependence can also be used
to measure the transverse polarization of positrons. The study of
the spin effects in crystals is   included in the program of
Future Circular Colliders non-collider studies.
\end{abstract}


\maketitle


The intensity of the averaged fields of atomic chains and planes
makes it possible to reach the Schwinger field strength of $E_0 =
m^2 c^3/|e|\hbar = 1.32\times10^{16} $ V/cm in the rest frame of
secondary SPS $e^\pm$ beams \cite{bar, kim, bai, ugg}. Forty years
ago, this fact enabled setting experiments at CERN using cooled
germanium crystals to observe synchrotron pair production and
radiation-demonstrating these processes with probabilities and
intensities exceeding those in amorphous matter by an order of
magnitude and more. Plans are in place to continue this research
at the FCC \cite{aga}, with a focus on strong-field QED spin
effects \cite{bai, rit, ber}.

Over the past decade, hundreds of studies have appeared
investigating similar spin effects in the interaction of $e^\pm$
beams with an intense laser field [8-11]. Most of these works
focus on the spin-flip effect and the uniform-field
approximation-concepts originally employed in early theoretical
studies of spin effects in crystals \cite{bar, bar2}. In the
present work, conducted within the framework of the program
\cite{aga} and utilizing simulation methods \cite{gui, syt} that
do not rely on the uniform-field approximation, we describe a
realistic experiment to observe positron self-polarization during
planar channeling in a bent crystal and demonstrate that the
underlying mechanism is governed by the spin dependence of the
radiation probability rather than by the spin-flip effect.

When $e^\pm$ move with a Lorentz factor $\gamma$ in an electric
field E, a relativistically enhanced magnetic field arises in the
$e^\pm$ comoving frame:
\begin {equation} 
\displaystyle{\bm H' = \gamma [\bm {E v}]}
\end{equation}
indicating a possible direction of $e^\pm$ polarization. In the
case of planar channeling, this vector is constantly directed
along the axis of crystal bending. The strong-field regime
\cite{bar, kim, bai, ugg, aga, rit, ber, gon, fed, yok, che, bar2,
gui} is characterized by the parameter
\begin {equation} 
\displaystyle{\chi = \gamma E/E_0 },
\end{equation}
the maximum values of which are listed in Table 1 for the maximum
energy $\varepsilon$ = 287 GeV (for CERN) and a germanium crystal
temperature of T = 100 K, as well as for the less extreme values
$\varepsilon$ = 120 GeV and T = 293 K used in experiments at
present.

\begin{table} 
    \caption{Parameters of the germanium (110) crystal plane field at temperatures T and $e^\pm$ energies $\varepsilon$ used in the experiments at SPS.}\label{tbl1}
\begin{threeparttable}
    \begin{tabular}{|c|c|c|c|c|c|c|}
        \hline
        $\varepsilon$, GeV & T, K & $u_1$, $10^{-10}$ cm & $V_0$, eV & $E_{max}$, $10^9$ V/cm & $\chi$( $E_{max}$) & $\varepsilon_{\chi=1}$, GeV\\
\hline
        120 & 293 & 8.5 & 32.7&9.57&0.17&706 \\
        \hline
        287 & 100 & 5.4 & 36.4&11.38&0.483&594 \\
        \hline
    \end{tabular}
\end{threeparttable}

\begin{minipage}{\linewidth}
\begin{spacing}{0.8}
\footnotesize \noindent $u_1$ is the root-mean-square amplitude of
atom thermal vibrations, $V_0$ is the amplitude of the averaged
potential variation, $E_{max}$ is the maximum electric field
strength, $\chi(E_{max})$ is the value of the parameter (2) at the
given field strength and energy, and $\varepsilon_{\chi =1}$ is
the energy at which the condition $\chi = 1$ is satisfied in a
field of such strength. The Doyle-Turner potential
parameterization was used in the calculations.
\end{spacing}
\end{minipage}
\end{table}

In calculating the radiation characteristics of polarized
positrons in an inhomogeneous crystal field, we will-as is
customary-employ the Baier-Katkov method \cite{bar,
kim,bai,ugg,ber,gon,fed,gui,syt,bai2}. Its most general spin
structure can be found in \cite{bai2, che}, but here we restrict
ourselves to the case of transverse polarization, for which the
probability of emitting a gamma-ray photon (simply photon below)
with energy $\omega$ and momentum $\bm k= \omega \bm n$ is
determined by the expression (using the relativistic system of
units $\hbar = c = 1$)
\begin {equation} 
\begin{array}{c}
\displaystyle{ d^3w=\frac{\alpha}{16 \pi^2} \frac{d^3k}{\omega}
\int dt_1 \int dt_2 \left\{ (\varepsilon^2 + \varepsilon'^2 + 2
\varepsilon
\varepsilon' \zeta_i \zeta_f )(\bm v_2-\bm n)(\bm v_1-\bm n) \right. }\\
\displaystyle{ \left. +\frac{\omega^2}{\gamma^2}
+i\frac{\omega}{\gamma}(\varepsilon' \bm \zeta_i + \varepsilon \bm
\zeta_f )\cdot (\bm v_2-\bm v_1) \times \bf n \right\} \exp
\left\{i\frac{\omega \varepsilon}{\varepsilon'}[t_2-t_1 -(\bm r_2
- \bm r_1) \bm n] \right\} },
\end{array}
\end{equation}
where $\bm v_1 = \bm v(t_1)$, $\bm v_2 = \bm v(t_2)$ is positron
velocity at times $t_{1,2}$. The vectors $\bm \zeta_i$ and $\bm
\zeta_f$ can be understood as either unit spin vectors of pure
states or polarization vectors of mixed states for the initial and
final positron, respectively.

The predominance of the specific vector direction (1) required for
the emergence of polarization in the positron channeling region
\cite{bar2} is ensured by bending the crystal \cite{tsy, eli}. A
reasonable balance between this predominance and the number of
channeled positrons is achieved at bending radii of $R \approx 4
R_{min}$ , where $R_{min} = |e| E_{max}/\varepsilon v$ is the
minimum radius value \cite{tsy}. Based on this, we selected R = 50
cm for $\varepsilon$ = 120 GeV and R = 100 cm for $\varepsilon$ =
287 GeV; these values are listed in Table II alongside other
parameters of the potential for bent (110) germanium planes.

\begin{table} 
    \caption{Potential parameters for bent (110) crystal planes of germanium at the temperatures and positron energies listed in Table \ref{tbl1}.}\label{tbl2}
\begin{threeparttable}
    \begin{tabular}{|c|c|c|c|c|c|c|c|}
    \hline
        $\varepsilon$, GeV & T, K & $V_b(\varepsilon$,R), eV & $\theta_b(\varepsilon$,R), $\mu$rad & $\gamma\theta_b$ & $E_{max}$, $10^9$ V/cm & $R_{min}$, cm& R, cm\\
    \hline
        120 & 293 & 16.34 & 16.5&3.88&9.57&12.5&50 \\
        \hline
        287 & 100 & 18.03 & 11.2&5.36&12.38&23.2&100 \\
    \hline
    \end{tabular}
\end{threeparttable}

\begin{minipage}{\linewidth}
\begin{spacing}{0.8}
\footnotesize \noindent $V_b(\varepsilon, R)$ is the amplitude of
change in the average potential of a bent crystal,
$\theta_b(\varepsilon, R) = \sqrt{2 V_b(\varepsilon,
R)/\varepsilon}$ is the corresponding critical channeling angle,
$R_{min},= eE_{max}/\varepsilon v$ is the minimum, and $R$ the
actual bending radius of the crystal used in calculations.
\end{spacing}
\end{minipage}
\end{table}

Based on the values of the critical angle $\theta_b$ given in
Table II, to ensure the efficiency of capture into the channeling
mode of at least 50 \%, the divergence of the Gaussian beam of
positrons incident on the crystal was chosen equal to the value of
5 $\mu rad$ previously achieved in similar experiments \cite{ugg}.

For the calculations, we proceed from the differential over both
photon energy and its emission direction angle probability of
emission over the time interval $(0, t)$:
\begin {equation} 
\begin{array}{c}
\displaystyle{\frac{dw^2_{\zeta_i,\zeta_f}}{d \omega d \Omega} =
\frac{\alpha \omega}{16 \pi^2 \varepsilon'^2} \left [
\frac{\omega^2}{\gamma^2}|J|^2 +(\varepsilon^2 + \varepsilon'^2)
|I|^2 + 2 \varepsilon \varepsilon' |I|^2 \zeta_i \zeta_f \right. } \\
\displaystyle{\left. -2 \frac{\omega}{\gamma} (\Re I_x \Im J - \Im
I_x \Re J) (\varepsilon' \zeta_i + \varepsilon \zeta_f ) \right ]
},
\end{array}
\end{equation}
where $\zeta_i$ and $\zeta_f$ are the projections of the spin
vector in the initial and final states onto the preferred
direction of vector (1), as well as from numerical methods [13,
14] for calculating the appearing in (4) integrals
\begin {equation} 
\displaystyle{J = \int_0^t \exp (i \phi (t'))dt',\hspace{1 cm} \bm
I =(I_x, I_y)=\int_0^t \left( \bm v(t)- \bm \theta \right)\exp (i
\phi (t'))dt'} ,
\end{equation}
\begin {equation} 
\displaystyle{ \phi (t) = \int_0^t  \dot{\phi} (t')dt' =
\frac{\varepsilon}{\varepsilon'}(\omega t - \bm k \bm r) =
\frac{\omega'}{2} \int_0^t  \left[1/\gamma^2 +(\bm v (t') - \bm
\theta)^2 \right]dt', \hspace{0.5 cm} \omega' = \frac{\omega
\varepsilon}{\varepsilon'}.}
\end{equation}
Let us clarify that the sign of the $e^\pm$ charge is taken into
account when calculating the velocity appearing in the integral
$I$ (5). Integrated over emission directions of corresponding spin
combinations of Eq. 4 yields the presented at Fig. 1 differential
with respect to photon energy spin-dependent $P_s$ and
spin-independent $P_0$ parts of radiation probability per unit
time as well as the differential with respect to photon energy
spin-dependent part $P_{sf}$ of the spin-flip radiation
probability per unit time. The values $W_0$,  $W_s$, $W_{sf}$ of
the above probabilities, integrated over photon energy, are
presented in Table III. Since the emission of soft photons has
little effect on the spin phenomena manifested mostly in the hard
part of the spectrum, the probability $W_0$ is given for the
emission of photons with energies exceeding 1 GeV.

For the calculations and simulations below, a crystal thickness of
$l = vt = 0.1$ mm was chosen; this satisfies two simultaneous
requirements: the thickness significantly exceeds the soft photon
formation length, while the change in the transverse energy
distribution of positrons due to incoherent scattering remains
negligible. It should be noted that the spin-dependent component
of the polarized positron radiation probability $P_s$ exceeds the
same of the spin-flip radiation probability $P_{sf}$ yet remains
many times smaller than the spin-independent part of the
probability $P_0$. Furthermore, the fundamental difference between
electron and positron radiation processes in crystals versus a
uniform field lies in the absence, in the latter case, of the
exponential decay in the hard part of the spectrum caused by
incoherent scattering in crystals.
\begin{figure} 
\label{Fig1}
 \begin{center}
\resizebox{70mm}{!}{\includegraphics{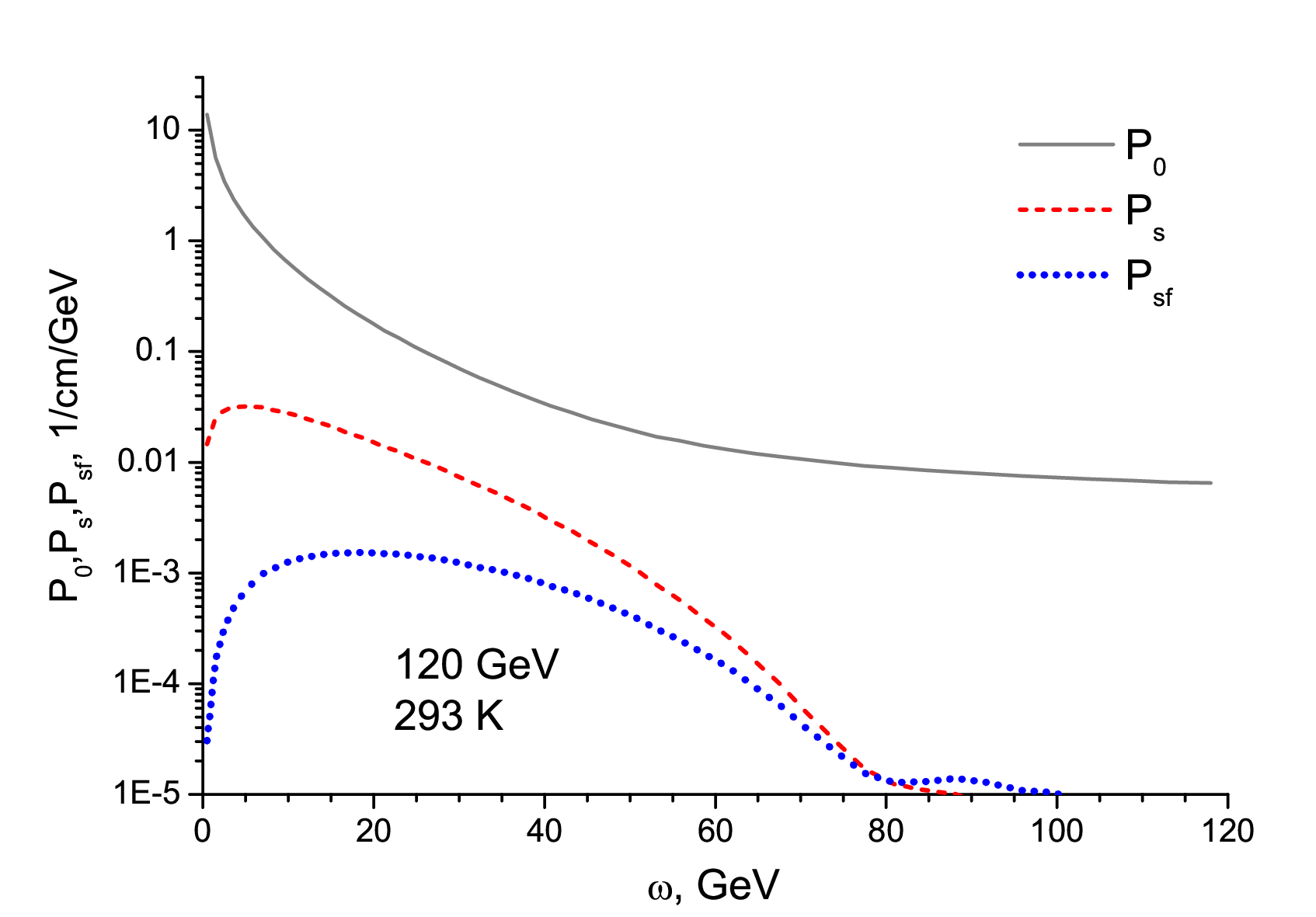}} \hspace{3 mm}
\resizebox{70mm}{!}{\includegraphics{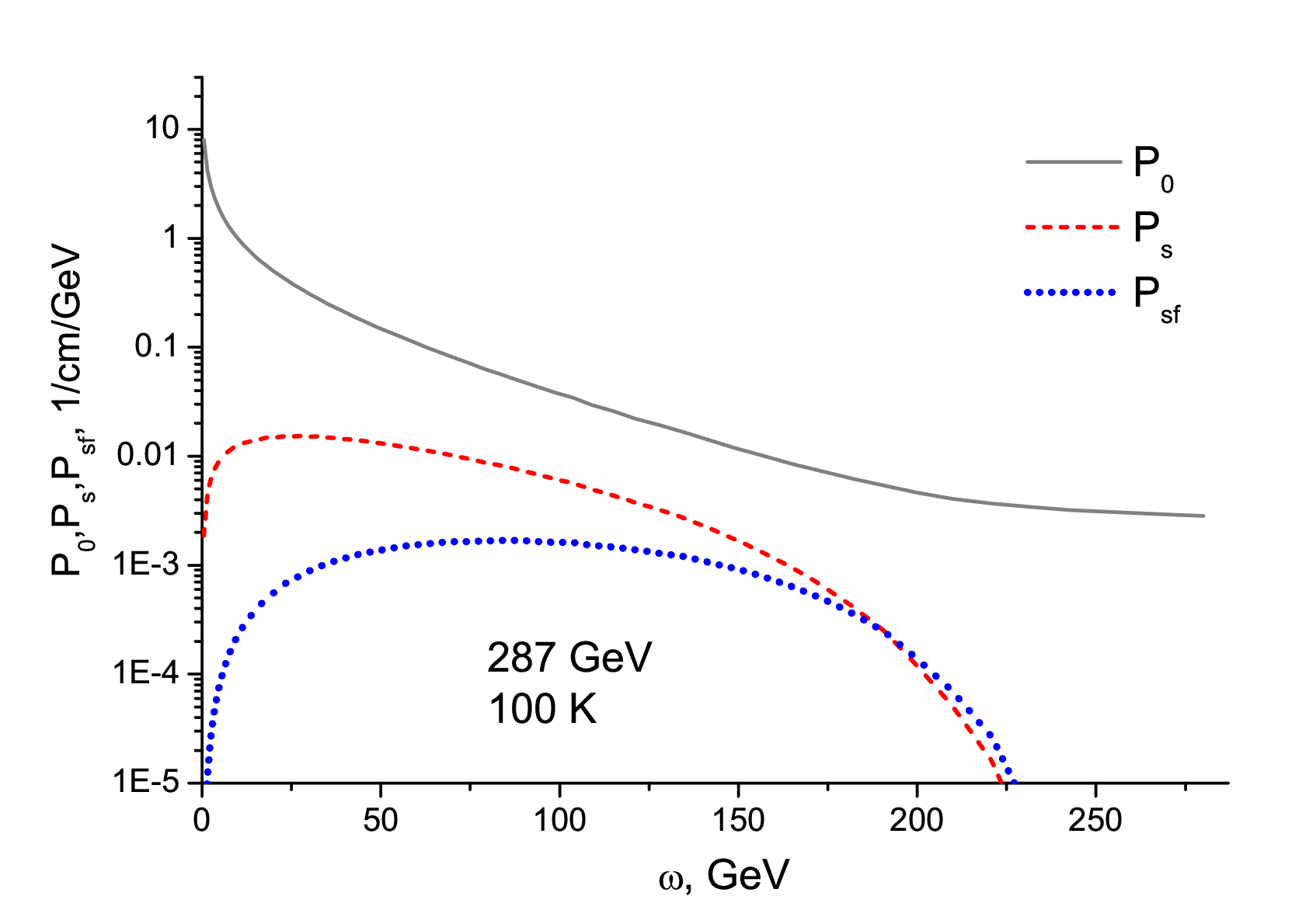}}\\
\caption{ Spectral distributions of the spin-dependent $P_s$,
$P_{sf}$ and spin-independent $P_0$ parts of the corresponding
spectral radiation probabilities by polarized positrons with
energies of 120 GeV and 287 GeV, integrated over photon emission
directions.}
\end{center}
\end{figure}

\begin{table} 
    \caption{Integral characteristics of positron radiation in bent crystals}\label{tbl3}
\begin{threeparttable}
    \begin{tabular}{|c|c|c|c|c|c|c|}
        \hline
        $\varepsilon$, GeV & T, K & $W_0$, $cm^{-1}$ & $W_s$, $cm^{-1}$ & $W_{sf}$, $cm^{-1}$ & $I$, GeV/cm & $<\omega>$ GeV\\
        \hline
        120 & 293 & 24.6 & 0.672&0.0559&235&9.55 \\
        \hline
        287 & 100 & 38.9 & 1.35&0.207&980&25.2 \\
        \hline
    \end{tabular}
\end{threeparttable}

\begin{minipage}{\linewidth}
\begin{spacing}{0.8}
\footnotesize \noindent Integrated values $W_0$, $W_s$, $W_{sf}$
of the spin-independent part of the probability P$_0$ and the
spin-dependent parts $P_s$, $P_{sf}$ of the probability of
polarized positron radiation and the probability of radiation with
spin flip respectively, the radiation intensity $I$, and the
average gamma-quantum energy $<\omega>$ for the examples from
Table 1.
\end{spacing}
\end{minipage}
\end{table}

Spectral dependencies of the polarization $\zeta$ acquired by
unpolarized positrons upon the emission of a single
photon-calculated using integrated formula (4) are presented in
Fig. 2 for the examples listed in Table I. Also shown are the
spectral dependencies of the normalized emission probability
$\zeta^2 P_0$. Since this quantity is used solely to select the
optimal photon energy based on the position of its maximum, it is
normalized in height to the maximum polarization value.

\begin{figure} 
\label{Fig2}
 \begin{center}
\resizebox{70mm}{!}{\includegraphics{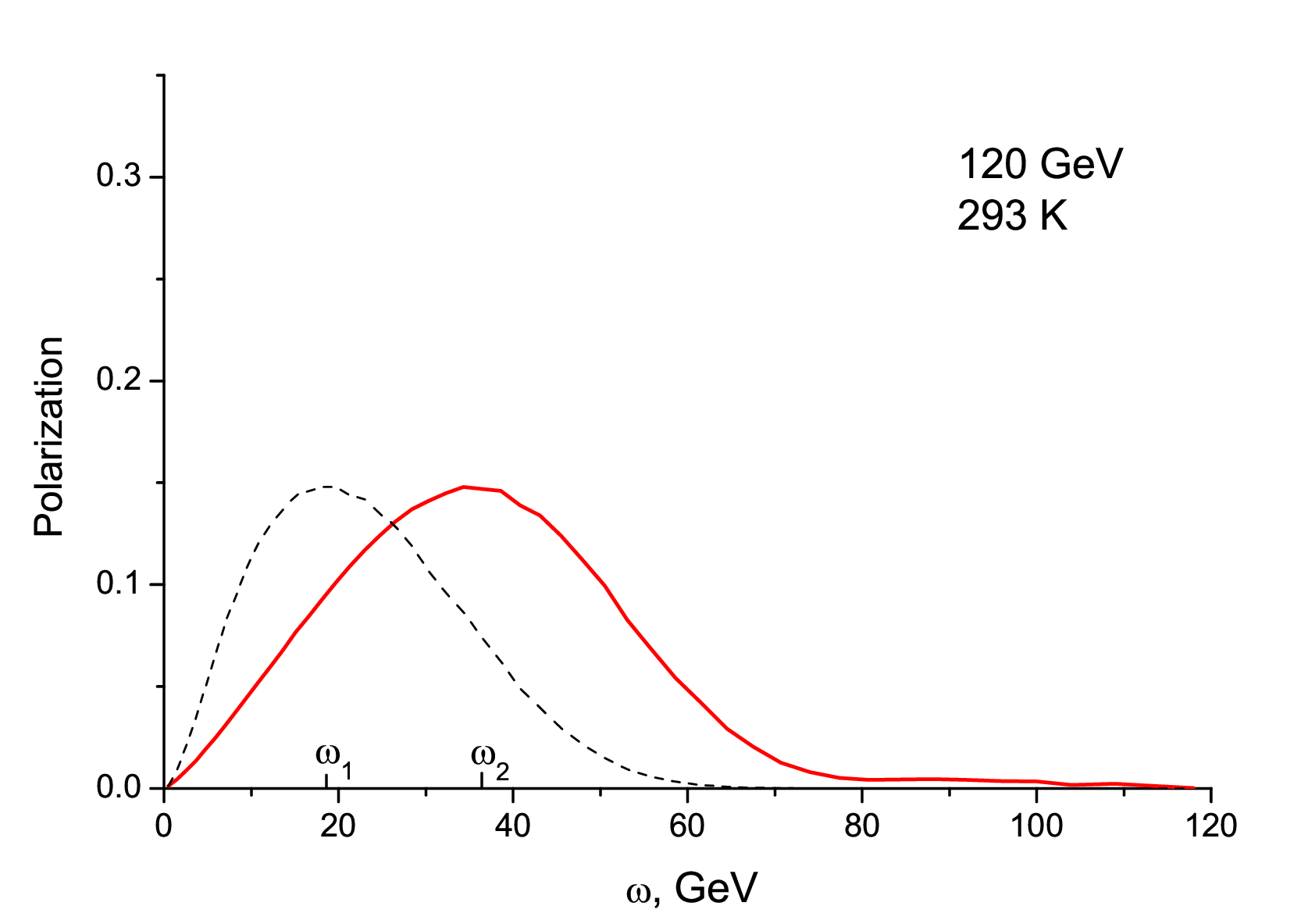}} \hspace{3 mm}
\resizebox{70mm}{!}{\includegraphics{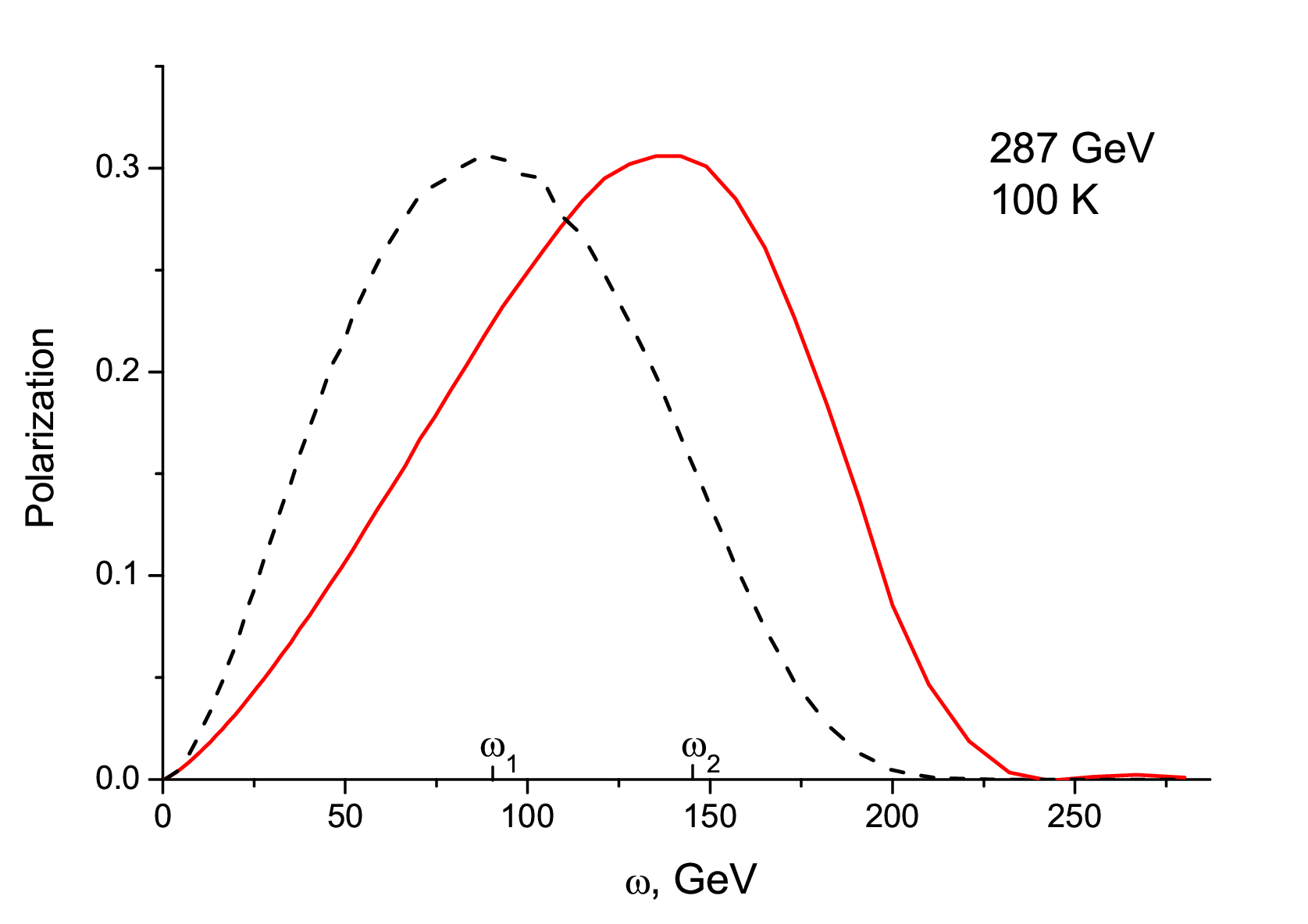}}\\
\caption{ Spectral dependences of the polarization (solid lines)
acquired upon photon emission by unpolarized positrons with
energies of 120 (left) and 287 GeV (right), as well as the
normalized emission probability (dashed lines).}
\end{center}
\end{figure}

The energies of gamma quanta $\omega_1$, $\omega_2$, at which the
maximum normalized radiation probability  and half that value are
achieved, as well as the polarization of positrons that occurs
during their emission, are given in Table IV. Assuming the photon
energy interval to be equal to 10 \%, based on the data in Fig. 1,
2, the proportion of positrons that acquire a polarization up to
15 \% in the first case and up to 30 \% in the second when
emitting hard photons in crystals about a millimeter thick can be
estimated as 3-5 \% of the number of channeling positrons.

\begin{table} 
    \caption{Characteristic  values of $e^\pm$ polarization and the photon energies at which they are attained.}\label{tbl4}
\begin{threeparttable}
    \begin{tabular}{|c|c|c|c|c|c|}
        \hline
        $\varepsilon$, GeV & T, K & $\omega_1$ , GeV & $\zeta_1$ & $\omega_2 , GeV $ & $\zeta_2$\\
        \hline
        120 & 293 & 18.6 & 0.096&36.3&0.148\\
        \hline
        287 & 100 & 91 & 0.224&144&0.303\\
        \hline
    \end{tabular}
\end{threeparttable}

\begin{minipage}{\linewidth}
\begin{spacing}{0.8}
\footnotesize \noindent $\omega_1$ and $\omega_2$ are photon
energies at which the maximum of the reduced emission probability
and half that value are reached, respectively, and $\zeta_1$ and
$\zeta_2$ are the positron polarizations upon the emission of
photons with such energies.
\end{spacing}
\end{minipage}
\end{table}

\begin{figure} 
\label{Fig3}
 \begin{center}
\resizebox{70mm}{!}{\includegraphics{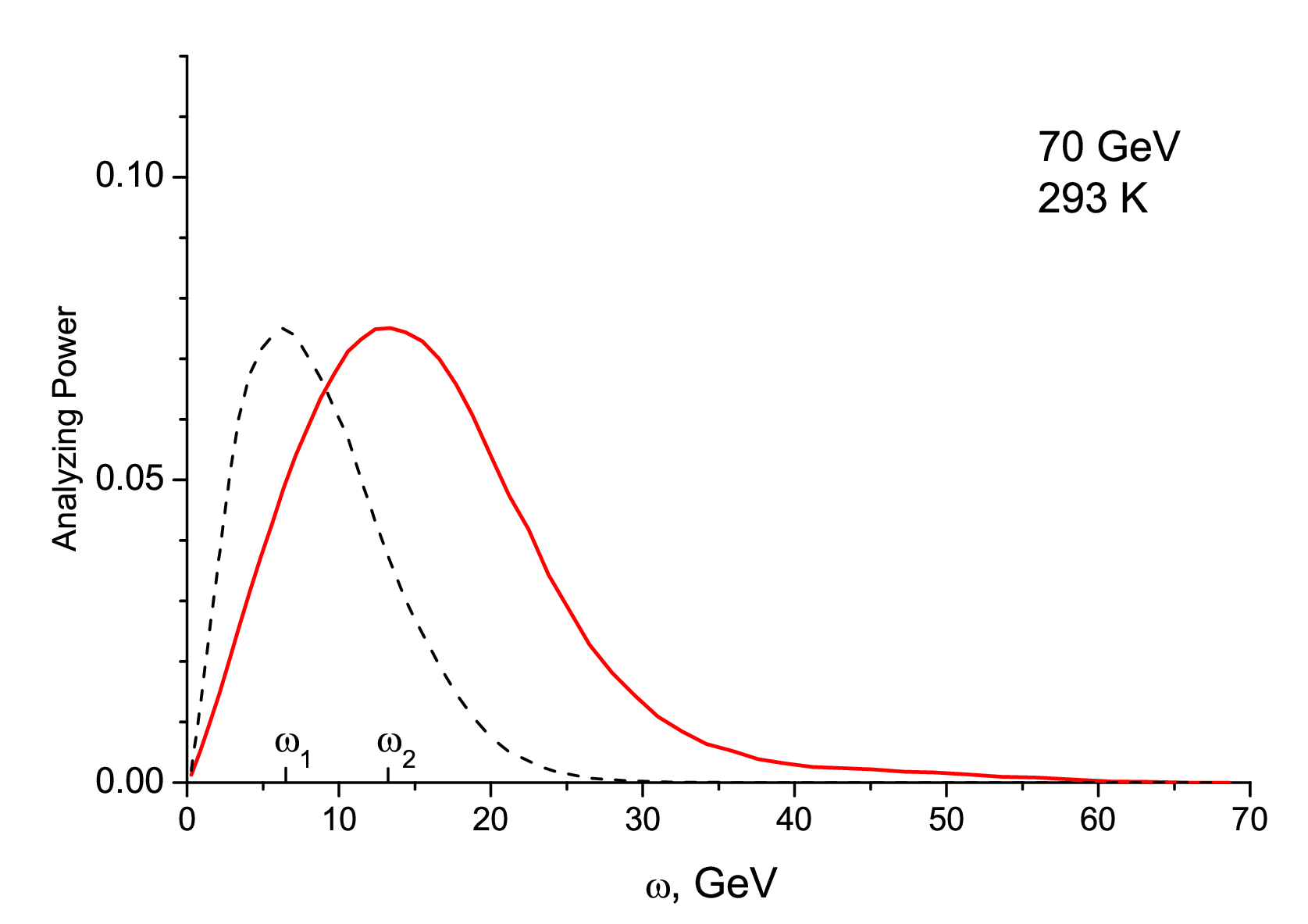}} \hspace{3 mm}
\resizebox{70mm}{!}{\includegraphics{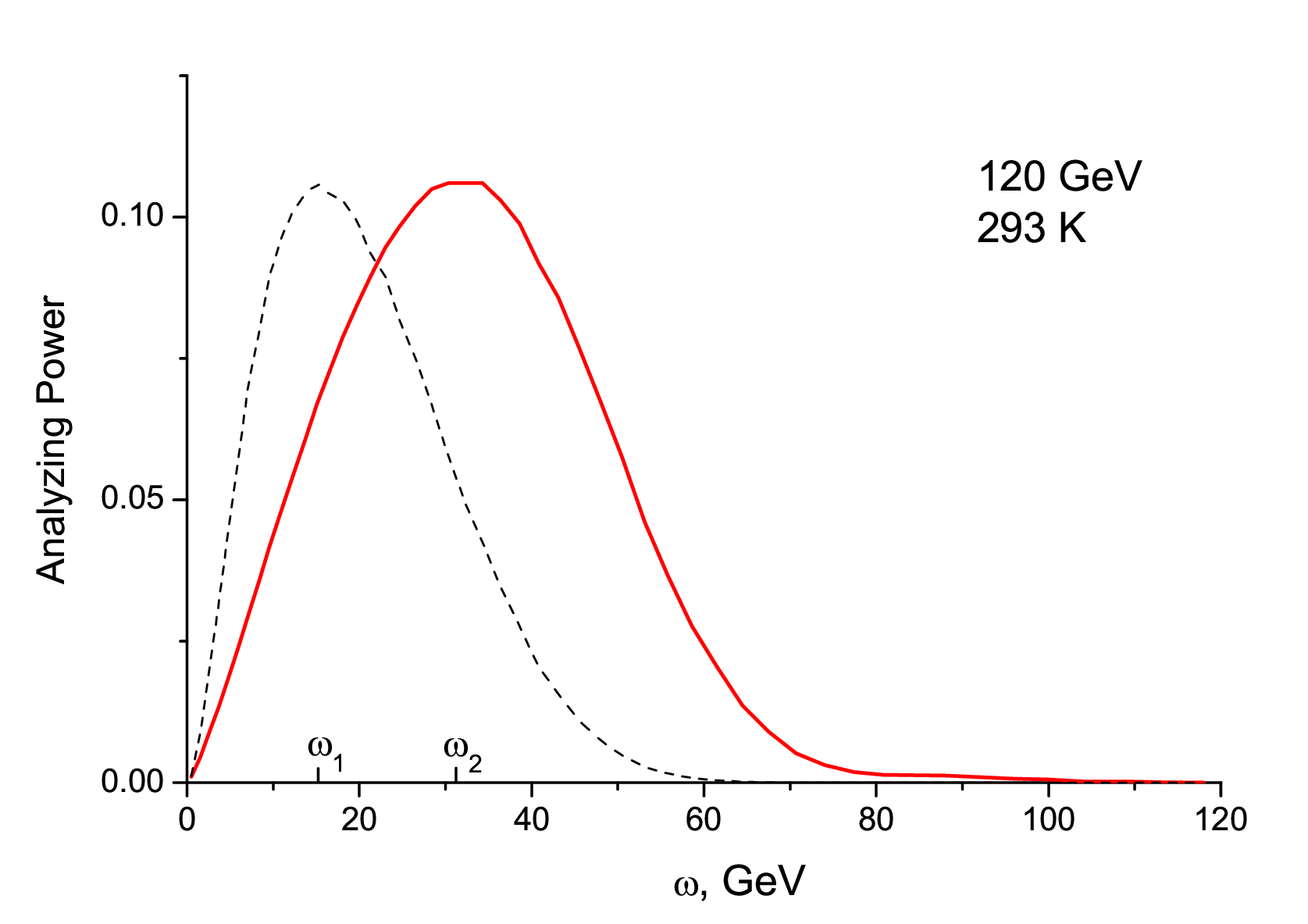}}\\
\caption{ Spectral dependences of the analyzing power (solid
lines) and the figure of merit (dashed lines) for the process of
photon emission by positrons with energies of 70 GeV, R = 30 cm
(left) and 120 GeV, R = 50 cm (right).}
\end{center}
\end{figure}

To measure the polarization acquired by positrons in a bent
crystal, in the absence of alternative methods, it is natural to
utilize the spin dependence of the radiation probability in
another bent crystal. The process of capturing positively charged
particles into the channeling mode in a bent crystal-after they
have passed through another bent crystal in the channeling mode-is
being investigated \cite{ban} as part of the preparations for an
experiment to measure the magnetic moment of charmed baryons
\cite{aio}. The spectral dependencies of the analyzing power $A =
P_s /P_0$ for the process of single photon emission by positrons
are shown in Fig. 3 for two cases from Table I. Also plotted are
the spectral dependencies of the figure of merit $A^2 P_0$,
normalized to the analyzing power maximum. Table V lists the
photon energies at which the maximum and half-maximum figure of
merit values are reached, along with the corresponding analyzing
power values.

\begin{table} 
    \caption{Characteristic  values of analyzing power and the gamma-ray energies at which they are attained.}\label{tbl5}
\begin{threeparttable}
    \begin{tabular}{|c|c|c|c|c|}
        \hline
        $\varepsilon$, GeV  & $\omega_1$, GeV & $A_1$ & $\omega_2$, GeV  & $A_2$\\
        \hline
        70  & 6.5 & 0.049&13.2&0.076\\
        \hline
        120 & 15.3 & 0.0675&31.3&0.107\\
        \hline
    \end{tabular}
\end{threeparttable}

\begin{minipage}{\linewidth}
\begin{spacing}{0.8}
\footnotesize \noindent $\omega_1$ and $\omega_2$ are the photon
energies at which the figure-of-merit maximum and half that value
are reached; $A_1$ and $A_2$ are the values of the analyzing power
for the emission of photons with such energies; positron energies
are 70 and 120 GeV; and the crystal temperature is 70 K.
\end{spacing}
\end{minipage}
\end{table}

The rapid decline in polarization at $\omega > 75$ GeV at
$\varepsilon = 120$ GeV and $\omega > 190$ GeV at $\varepsilon =
287$ GeV and analyzing power at $\omega > 25$ GeV at $\varepsilon
= 70$ GeV and $\omega > 55$ GeV at $\varepsilon = 120$ GeV is
associated with a same of the spin-dependent parts of the
radiation probability $P_s$, $P_{sf}$, contrasting with the
absence of a decline of the spin-independent part $P_0$ - see Fig.
1. This effect qualitatively distinguishes the crystal case from
the homogeneous field case and stems from incoherent positron
scattering in crystals; the uncorrelated nature of which results
in nullifying of its contribution to the spin dependence of the
radiation probability (4).

Thus, the data presented in Figures 2 and 3 and Tables IV and V
demonstrate that the emission of hard photons-defined here as
photons with energies exceeding at least $\omega_1$-is accompanied
by the emergence of considerable positron polarization, as well as
a spin dependence of the emission probability that allows this
polarization to be measured. In sufficiently thin crystals,
positrons that have emitted gamma-ray photons with energies
several times higher than the mean energy $<\omega>$ can be
energetically separated from the bulk of the positrons (which
exhibit lower polarization), even in the presence of concurrent
multiple soft photon emission.

To describe the evolution of the positron spectrum and
polarization in a crystal of any length and to determine the
optimal experimental conditions for observing the effect in
question, it is necessary to simulate the process of multiple
photon emission. The lengths of the simulation segments must both
significantly exceed the photon formation lengths and ensure the
preservation of the positron motion characteristics-thereby
allowing the use of radiation probability per unit length. This
necessitates abandoning the assumption of low radiation
probability over the simulation trajectory segment and using the
exponential decay law to determine the point of emission. The
photon energy is sampled using a differential radiation
probability that depends on the initial polarization. The final
polarization of the statistical positron ensemble, which had a
value of $\zeta_i$ prior to emission, is determined by the formula
\cite{ber,yok,che}

\begin {equation} 
\zeta_f =  \frac{ \displaystyle{ 2 \varepsilon \varepsilon'
\zeta_i \int |I|^2 d \bm\theta - \frac{2}{\gamma} \omega
\varepsilon \int (\Re I_x \Im J - \Im I_x \Re J) d \bm \theta } }
{\displaystyle{ \frac{\omega^2}{\gamma^2} \int |J|^2 d \bm \theta
+ (\varepsilon^2 + \varepsilon'^2)\int |I|^2 d \bm \theta
-\frac{2}{\gamma} \omega \varepsilon' \zeta_i \int (\Re I_x \Im J
- \Im I_x \Re J) d \bm \theta } }.
\end{equation}
It is also necessary to adjust the positron polarization in cases
where the sampled coordinate falls outside the simulation segment
and photon emission does not occur \cite{bar,yok,der}. To do this,
it is convenient to switch from the number $n$ and the
polarization $\zeta_i$ of the positron statistical ensemble prior
to radiation to the numbers of positrons
\begin {equation} 
\displaystyle{n_{\pm 1} = \frac{n}{2} (1 \pm \zeta_i)}
\end{equation}
with polarizations $\zeta = \pm 1$, account for the decrease in
the populations of these states over the modelling segment length
using the relation
\begin {equation} 
\displaystyle{n'_{\pm 1} = n_{\pm 1} e^{-w_{\pm 1}} }
\end{equation}
and proceed to the number and polarization of positrons leaving
the simulation segment
\begin {equation} 
\displaystyle{n' = n'_{-1} + n'_{+1}, \hspace{1 cm} \zeta_f =
\frac{n'_{-1} - n'_{+1}}{n'} }
\end{equation}
Figure 4 shows plots of the spectral distributions, polarization,
and normalized spectral distributions of channeled positrons
obtained using the described procedure for crystal thicknesses of
l = 0.5, 2, and 5 mm, at the initial energy of 120 GeV and crystal
temperature T = 293 K, and at the energy of 287 GeV and crystal
temperature T = 100 K. For l = 0.5 mm, peak polarization values of
$\zeta \approx 15$ \% and $\zeta \approx 30$ \% are reached in the
region of the sharp spectrum drop-off, populated by a small number
of positrons that have emitted hard photons with energies of 30-50
GeV and 120-160 GeV in the first and second cases, respectively.

\begin{figure} 
\label{Fig4}
 \begin{center}
\resizebox{80mm}{!}{\includegraphics{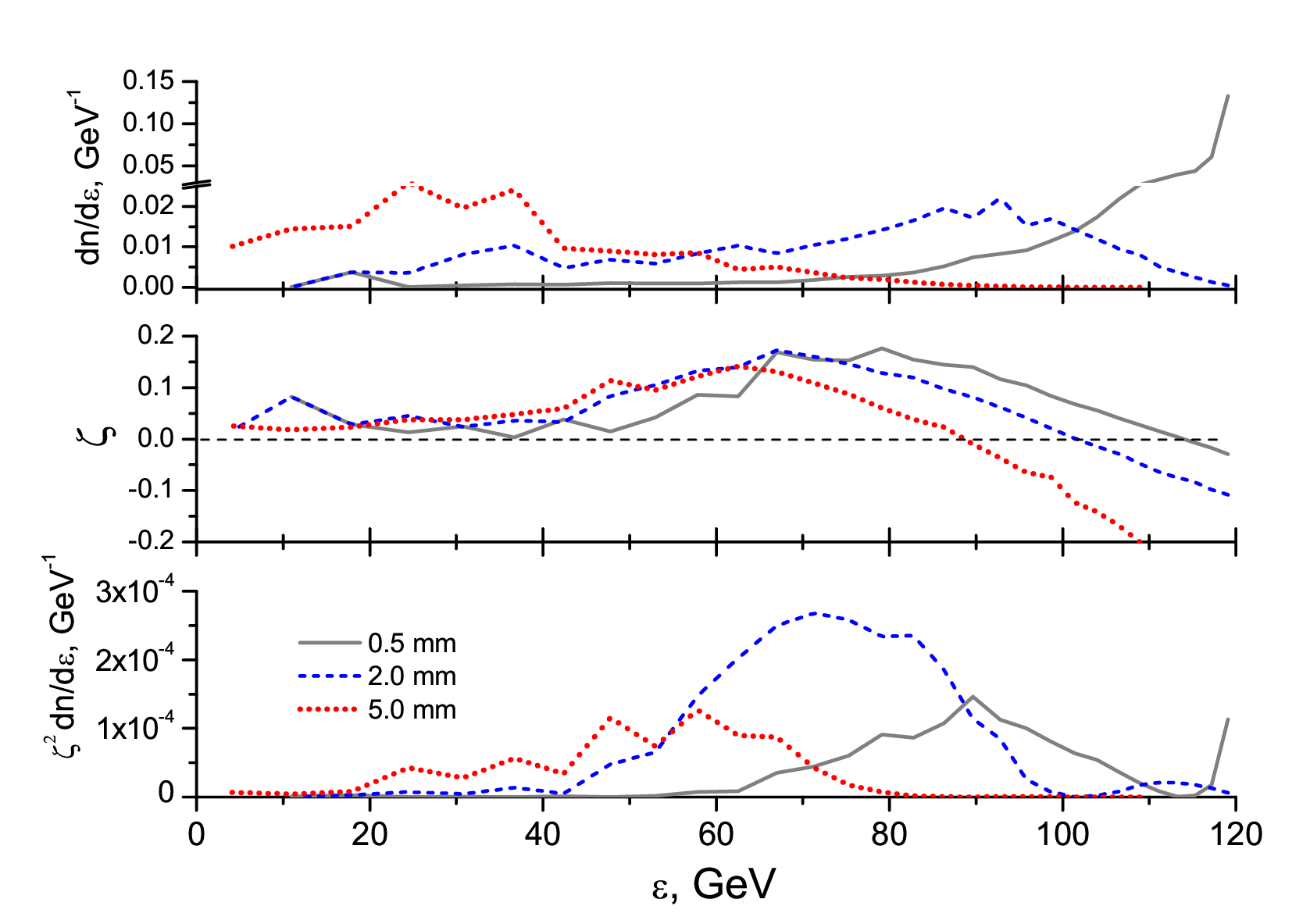}} \hspace{-3 mm}
\resizebox{80mm}{!}{\includegraphics{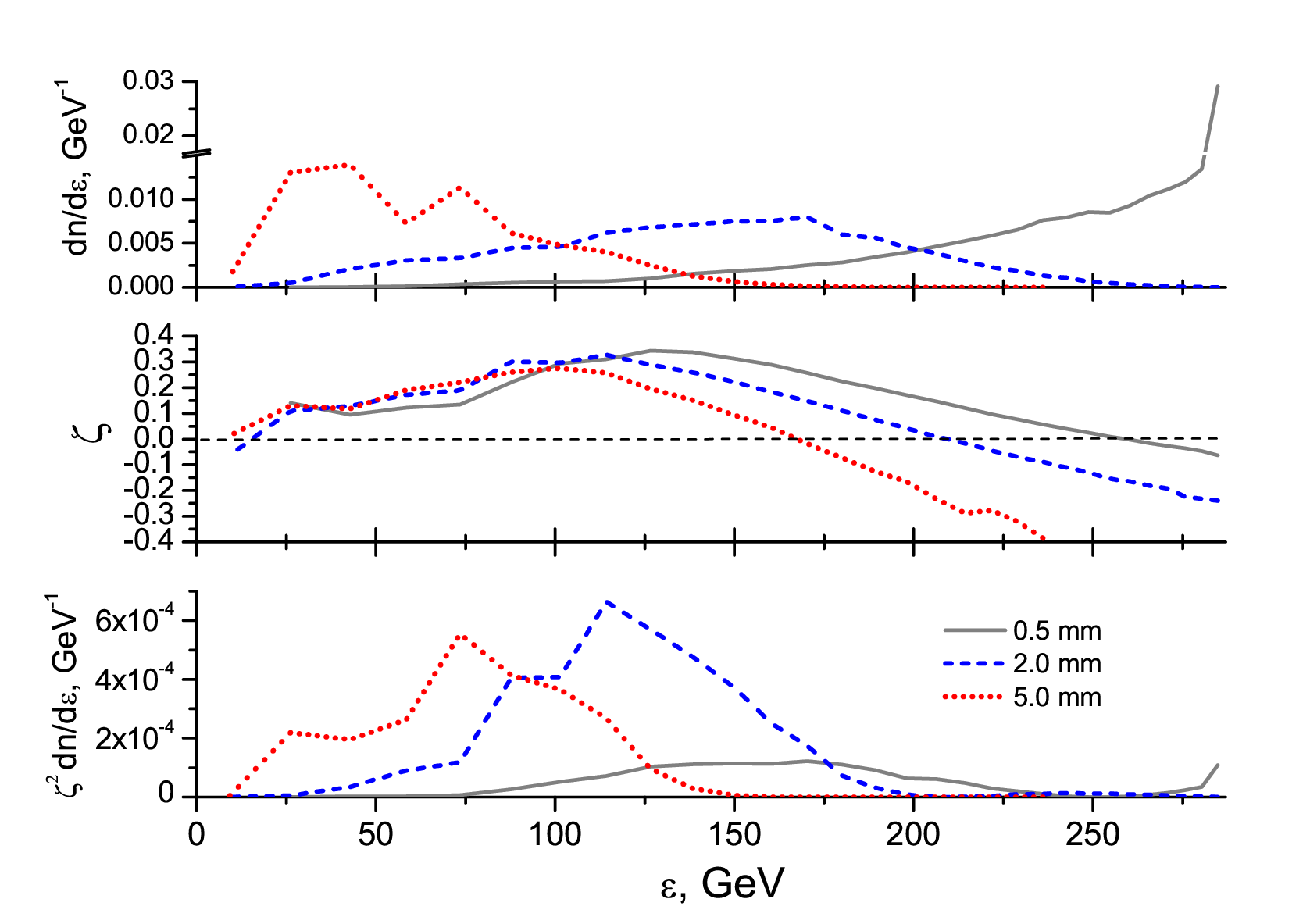}}\\
\caption{ Spectral distributions of channeled positrons, their
polarizations, and normalized distributions for an initial energy
of 120 GeV and T = 293 K (left) and an initial energy of 287 GeV
and T = 100 K (right), with crystal thicknesses of l = 0.5, 2.0,
and 5.0 mm.}
\end{center}
\end{figure}

More numerous positrons, experiencing minimal energy losses,
acquire a polarization of only 3-5 \% of the opposite sign at l =
0.5 mm. These positrons form small right-hand side peaks of the
normalized spectral distribution at positron energies close to the
initial ones. The peaks of normalized positron spectral
distributions in crystals with a thickness of 0.5 mm at $\omega =
80-100 GeV$ and $\omega = 120-200 GeV$ are rather low and
positioned in the areas different from that of maximum spectral
distributions and polarization, what reflects the low efficiency
of polarized positron production in thin crystals. However, as the
crystal length increases, the peaks of all three distributions
shift towards lower positron energies and, at the thickness of l =
2.0 mm, the position of the peak of the normalized spectral
distribution already overlaps rather well with the regions of
maximum spectral distribution and polarization. However,
increasing the crystal thickness further to l = 5 mm leads to a
decrease in intensity, polarization and optimal energy, determined
by the position of the peak of the normalized energy distribution,
which do not contribute to either the further use of the resulting
polarized beams or the measurement of the degree of their
polarization. Note that the decrease in polarization at positron
energies, lower than the energy of the peaks of the normalized
distributions, is due to the illustrated by figures 1-3
suppression of coherent spin effects in the emission of hard
photons while preserving incoherent contribution to the latter.

Given the decrease in positron polarization and energy, as well as
the slowing growth of the normalized spectral distribution peak
height as crystal thickness increases, a crystal length of $l \sim
2.0$ mm represents a natural choice for observing the positron
self-polarization effect in bent crystals at both energies under
consideration. At an initial energy of 120 GeV, approximately 78
\% of the 60 \% of positrons that enter the channeling mode upon
incidence avoid dechanneling, resulting in a total channeling
efficiency of 47 \%. With the energy distribution height near the
normalized distribution maximum at approximately $0.01 e^+/GeV$,
the yield of positrons with energies of 70-90 GeV and a
polarization of about 15 \% is estimated at approximately $0.01
e^+/GeV$ per incident positron or 0.1 for 10 GeV positron energy
interval. The probability of positron capture by the analyzing
crystal can be estimated as 0.2 and the relative number of
positrons, which emit hard photon on its 0.5 - 1 mm length as
0.02. Provided that the number of particles necessary for  $3
\sigma $ polarization confirmation is $(3 \zeta A)^{-2}$ with
$\zeta = 0.15$ and $A = 0.075$ one comes to the estimate $4 \times
10^8$ of the necessary 120 GeV positrons at $5 \mu rad$ beam
divergence. An estimate of $2\times 10^7 e^+$ is obtained in a
similar way for the case with an initial positron energy of 287
GeV.

So high statistics required to measure positron polarization is
largely due to the fact that, under the conditions considered, the
quantum radiation regime is not fully attained (see Table I). This
limitation can be overcome without increasing the energy by moving
to a scenario involving an atomic-chain field \cite{aga, tik},
being more than five times stronger. Investigating this case will
require accounting for the influence on the spin not only of the
strong quasi-uniform transverse field (1) but also of the
elliptical polarization of crystal field harmonics \cite{tik2,
gui2}.

\end{document}